\documentclass[letterpaper]{article}
\usepackage{aaai2027}
\usepackage{comment}
\usepackage{makecell}
\usepackage[hyphens]{url}
\usepackage{graphicx}
\usepackage{natbib}
\usepackage{caption}
\usepackage{algorithm}
\usepackage[noend]{algpseudocode}

\usepackage{newfloat}
\usepackage{listings}
\DeclareCaptionStyle{ruled}{labelfont=normalfont,labelsep=colon,strut=off}
\floatstyle{ruled}
\newfloat{listing}{tb}{lst}{}
\floatname{listing}{Listing}

\usepackage{booktabs}

\usepackage{amsmath,amssymb,amsfonts}
\usepackage{textcomp}
\usepackage{multirow}
\usepackage{subcaption}

\usepackage{booktabs}
\usepackage{makecell}
\usepackage{xcolor}
\usepackage{multirow}
\usepackage{amsmath}

\graphicspath{{Figure/}}

\title{PIAD: Prior-Internalized Adaptive Decomposition of Motion-Semantic Layers in X-ray Coronary Angiography Videos}

\author{
Shuang Liang\textsuperscript{\rm 1},
Zhicheng Liu\textsuperscript{\rm 1},
Chunyi Yang\textsuperscript{\rm 1},
Tianliang Yao\textsuperscript{\rm 2,3},
Yu Wang\textsuperscript{\rm 1},
Peng Qi\textsuperscript{\rm 2,*}
}

\affiliations{
\textsuperscript{\rm 1}School of Computer Science and Technology, Tongji University, Shanghai 200092, China\\
\textsuperscript{\rm 2}Department of Control Science and Engineering, College of Electronic and Information Engineering, and Shanghai Institute of Intelligent Science and Technology, Tongji University, Shanghai 200092, China\\
\textsuperscript{\rm 3}Department of Electronic Engineering, The Chinese University of Hong Kong, Hong Kong SAR 999077, China\\
\textsuperscript{*}Corresponding author: Peng Qi (pqi@tongji.edu.cn)
}

\begin{document}

\maketitle

\begin{abstract}
In X-ray coronary angiography (XCA) videos, rigid anatomical structures, deformable soft tissue, and contrast-agent flow are densely superimposed across space and time, making it difficult to isolate vascular information from complex background dynamics.
To separate these overlapping components, we propose \textbf{Prior-Internalized Adaptive Decomposition (PIAD)}, which first factorizes XCA dynamics into rigid, soft, and fluid components through \textbf{Rigid--Soft--Fluid decomposition (RSF)}, aligning the decomposition with the underlying physical processes. To address mask dependence and redundant network capacity, PIAD further introduces \textbf{Spatial Prior Internalization (SPI)} and \textbf{Differentiable Capacity Adaptation (DCA)}. 
SPI internalizes vascular priors through branch-specific reconstruction objectives and controlled gradient isolation, removing the need for explicit masks at inference. 
This converts a static external dependency into dynamic internal guidance that is jointly refined with the decomposition process. 
DCA parameterizes sub-network widths as continuous learnable variables and jointly optimizes reconstruction fidelity and enabled capacity, thereby reducing redundant representations and cross-layer interference. Across multiple datasets and segmentation backbones, PIAD improves downstream vessel segmentation and produces cleaner, more robust, and more transferable vascular representations, even under weak contrast filling, complex anatomical motion, and unfavorable acquisition angles.

\end{abstract}

\begin{figure*}[!ht]
  \centering
  \includegraphics[width=0.98\textwidth]{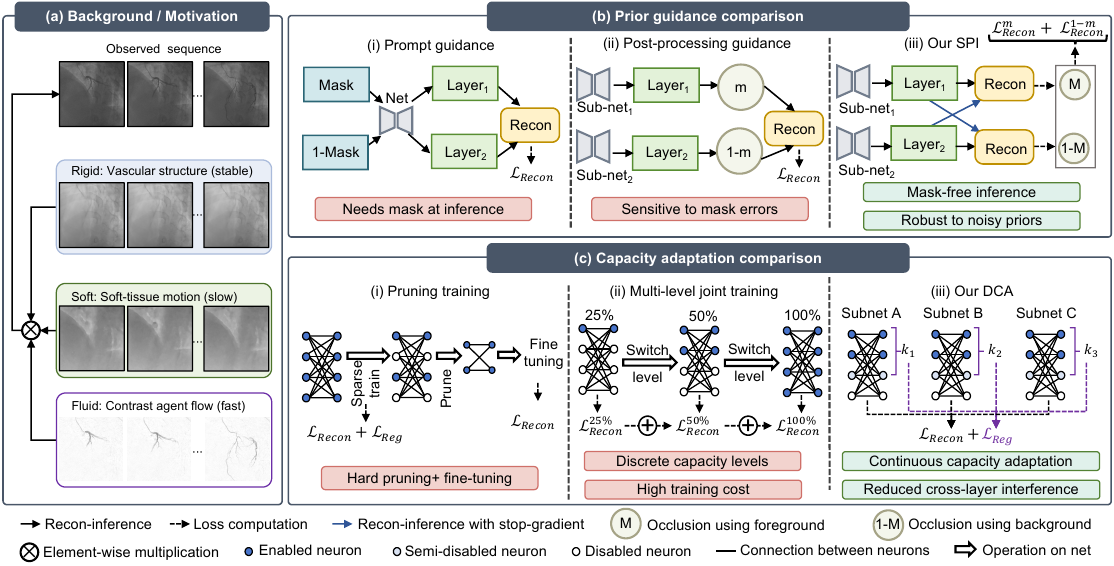}
  \caption{\textbf{Overview of the motivation and novelty of PIAD.} (a) The observed DSA sequence is decomposed into rigid, soft, and fluid components corresponding to stable vascular structures, slowly varying soft-tissue motion, and fast contrast-agent flow, respectively. (b) Compared with existing prior-guidance and network-width adaptation strategies, the proposed SPI integrates complementary priors into intermediate reconstruction layers, while DCA continuously adapts subnet capacity during training.}
  \label{fig:ThreeTrainingStrategies}
  \vspace{-10pt}
\end{figure*}

\section{Introduction}

Video decomposition seeks to explain an observed sequence through a set of latent layers associated with distinct objects, motions, or physical processes. Unlike conventional segmentation, these layers are not necessarily spatially disjoint: semi-transparent components may overlap and jointly contribute to the appearance of each pixel. This makes the problem ambiguous under dynamic motion and intensity variation, as multiple latent configurations can produce similar observations~\cite{wang2022unsupervised, kasten2021layered}. Effective decomposition therefore requires constraints beyond reconstruction fidelity to preserve the structural and temporal coherence of each latent component~\cite{yuan2026systematic}.

X-ray coronary angiography (XCA) is routinely used to visualize coronary arteries, assess vascular abnormalities, and provide imaging guidance during interventional procedures \cite{yao2025real, yao2026hierachical, wang2026sample, zhao2026vision, yao2023enhancing}. However, contrast-enhanced vessels are often weak, thin, and transient, while simultaneously overlapping with moving anatomical structures, non-rigid soft tissue, and acquisition-induced background variations~\cite{ma2019accurate, hao2020vessel,hong2026infusion,gao2026iterative}. These factors can obscure distal branches and boundaries, limiting the reliability of segmentation and downstream quantitative analysis. Accurate decomposition is therefore clinically relevant for improving vascular visibility, preserving coronary topology, and providing more reliable visual information for computer-assisted angiographic analysis and image-guided intervention~\cite{yao2026advancing, yao2025real_track, zheng2026temporal, chen2026learning, tang2026perception}.

A common solution is to introduce segmentation masks as spatial priors for layer generation or output composition~\cite{wang2022matteformer}. However, this paradigm faces two limitations in XCA videos. First, it creates an explicit dependence on prior quality. Coronary vessels are thin, low-contrast, and topologically complex, making segmentation masks susceptible to missing branches and false responses~\cite{tajbakhsh2020embracing,huang2026vascular}. When these masks directly participate in inference, their errors propagate into the decomposed layers, potentially suppressing clinically relevant vascular structures. Second, reconstruction-based decomposition is underdetermined: multiple sub-networks may explain the same image content. With excessive representation capacity, different branches can encode overlapping structures, weakening layer identifiability~\cite{locatello2019challenging, yu2020gradient}. Existing pruning and dynamic routing methods mainly optimize the trade-off between efficiency and accuracy~\cite{lin2017runtime, yang2019condconv}, rather than controlling capacity to improve decomposition fidelity.

This work introduces the \textbf{Prior-Internalized Adaptive Decomposition (PIAD)} framework to reduce layer ambiguity in XCA video decomposition. First, \textbf{Rigid--Soft--Fluid decomposition (RSF)} replaces object-based layer definitions with motion-semantic factors corresponding to rigid anatomical displacement, non-rigid tissue deformation, and contrast-agent flow. This representation better reflects the dynamic composition of XCA videos while allowing physically distinct components to overlap spatially. Second, \textbf{Spatial Prior Internalization (SPI)} embeds vascular priors through branch-specific reconstruction objectives and controlled gradient propagation, avoiding explicit mask dependence during inference. Third, \textbf{Differentiable Capacity Adaptation (DCA)} formulates sub-network width as a continuous learnable variable and jointly optimizes reconstruction fidelity and enabled capacity, reducing redundant information sharing across latent branches. PIAD reframes XCA decomposition as motion-aware, prior-internalized, and capacity-adaptive representation learning, improving background suppression while preserving vascular structures for downstream coronary analysis.

The main contributions are summarized as follows:
\begin{itemize}
    \item A motion-semantic \textbf{RSF formulation} is introduced to decompose XCA videos into rigid, soft, and fluid factors, aligning the latent layers with anatomical motion, tissue deformation, and contrast-agent dynamics.

    \item A \textbf{SPI strategy} is developed to encode vascular partition priors through branch-specific reconstruction and gradient isolation, enabling mask-free inference and reducing direct error propagation from imperfect priors.

    \item A \textbf{DCA mechanism} is proposed to learn continuous sub-network capacities from reconstruction objectives, reducing cross-layer interference without discrete width selection, hard pruning, or post-pruning fine-tuning.
\end{itemize}

\section{Related Work}

\textbf{Video Decomposition and Layer Definition.}
Video decomposition methods differ primarily in how individual layers are defined. Object-centric approaches, such as DeformableSprites~\cite{DeformableSprites}, separate foreground objects from background content using segmentation cues, appearance consistency, and spatiotemporal motion. Frequency-based methods, including NIR~\cite{NIR} and NeRD-Rain~\cite{NeRD-Rain}, distinguish background signals from transient artifacts according to differences in their spectral characteristics. For XCA videos, DeNVeR~\cite{DeNVeR} extracts vascular trajectories by exploiting the directional consistency between contrast-agent
propagation and vascular structures.

\textbf{Prior-Guided Video Decomposition.}
Segmentation priors have been incorporated into video decomposition through two main strategies. The first uses priors as explicit conditioning inputs [Fig.~\ref{fig:ThreeTrainingStrategies}(b)(i)]. Methods such as Omnimatte~\cite{omnimatte, omnimatteG, omnimatteE}, SAM-I2V~\cite{SAM-I2V,SAM-I2V++}, and
LayerDecomp~\cite{LayerDecomp} provide masks or semantic prompts to a network to guide the generation of different layers. The second strategy performs output-level composition [Fig.~\ref{fig:ThreeTrainingStrategies}(b)(ii)]. Representative methods, including Double-DIP~\cite{Double-DIP}, VDP~\cite{VDP}, Hashing-NVD~\cite{Hashing-NVD}, and Hyper-NVD~\cite{Hyper-NVD}, use prior masks to combine or constrain the outputs of independently optimized networks.
Both strategies retain an explicit mask dependence at inference, linking 
decomposition quality to prior accuracy.
\textbf{SPI [Fig.~\ref{fig:ThreeTrainingStrategies}(b)(iii)]} instead internalizes 
the prior as a dynamic training constraint. It uses localized reconstruction 
objectives and gradient isolation to guide each sub-network toward its designated 
component during optimization. The spatial prior is thereby encoded into the 
network parameters, removing the need for masks at inference and enabling a 
synergistic loop where the prior and decomposition are jointly refined.

\textbf{Network Capacity adaptation.} 
Adaptive network capacity adjustment aims to automatically optimize net-width, such as hidden layer dimensions or filter counts, during the training phase. 
The first is pruning-based training [Fig.~\ref{fig:ThreeTrainingStrategies}(c)(i)], which regularizes individual parameter values rather than structural network width. This leaves numerous intermediate-magnitude parameters without a clear compression boundary, so hard pruning inevitably requires subsequent fine-tuning (e.g., DepGraph~\cite{DepGraph}).
The second approach is multi-level joint training [Fig.~\ref{fig:ThreeTrainingStrategies}(c)(ii)], which relies on dynamic switching among predefined discrete capacity levels, failing to achieve continuous adjustment of network width. 
Furthermore, it must sum the reconstruction losses from all predefined capacity levels at each iteration, substantially increasing training overhead (e.g., DSN~\cite{DSN}).
In contrast, our \textbf{DCA[Fig.~\ref{fig:ThreeTrainingStrategies}(c)(iii)]} aims to suppress cross-layer information crosstalk by searching for optimal capacity allocations. 
Our method adaptively deduces the optimal resource allocation through the joint optimization of reconstruction fidelity and sub-net capacity, entirely eliminating the need for fine-tuning while boosting decoupling quality.

\section{Methodology}
\label{PIAD}

\subsection{Overview}
Let $Y\in\mathbb{R}_{+}^{H\times W\times T}$ denote a normalized XCA sequence. According to the Cumulative Transmission Imaging Analysis~\cite{SSCVS}, the proposed Prior-Internalized Adaptive Decomposition (PIAD) models $Y$ as the multiplicative interaction of three latent factors ($Y=\widehat{Y}+\varepsilon$): 
\begin{equation}
\widehat{Y} = \Psi(R,S,F) = R\odot S\odot F 
\label{eq:formation_model}
\end{equation}
where $R$, $S$, and $F$ represent rigid anatomical structures, non-rigid soft-tissue motion, and contrast-agent flow, respectively; $\odot$ denotes element-wise multiplication; and $\varepsilon$ collects unmodeled residuals.
If our framework is applied to ordinary photographic images (rather than medical images),
$\odot$
in Eq.~\eqref{eq:formation_model} should be replaced by element-wise addition.

\begin{figure*}[t]
\vspace{-15pt}
  \centering
  \includegraphics[width=\textwidth]{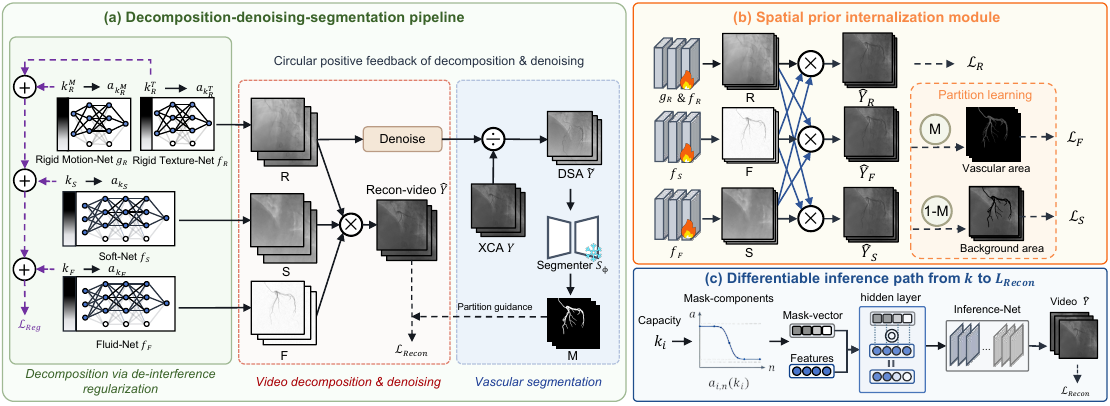}
  \caption{\textbf{Overview of the PIAD framework.} (a) RSF decomposes an XCA sequence into rigid, soft, and fluid components through motion-specific implicit representations and gradient-isolated reconstruction. (b) SPI internalizes vascular partition priors through component-specific reconstruction objectives and closed-loop prior refinement. 
  (c) DCA is the first to establish a differentiable inference path between the enabled capacity $k$ and the reconstruction quality evaluation loss $\mathcal{L}_{\text{recon}}$.}
  \label{fig:framework}
  \vspace{-10pt}
\end{figure*}

As illustrated in Fig.~\ref{fig:framework}, PIAD contains three coordinated components. Rigid--Soft--Fluid decomposition (RSF) defines motion-semantic latent factors through dedicated implicit neural representations. Spatial Prior Internalization (SPI) embeds vascular partition priors into component-specific reconstruction objectives. Differentiable Capacity Adaptation (DCA) learns the enabled width of each sub-network according to its representation demand.

Let $\Theta = \{\theta_{R},\theta_{g},\theta_{S},\theta_{F}\}$ collect the parameters of $f_R$, $g_R$, $f_S$, and $f_F$, and let $\mathbf{k}=\{k_R^{M},k_R^{T},k_S,k_F\}$ denote their capacity variables. PIAD jointly solves
\begin{equation}
(\Theta^{*},\mathbf{k}^{*})
=
\arg\min_{\Theta,\mathbf{k}\in[0,1]^4}
\mathcal{L}_{\mathrm{Recon}}(\Theta,\mathbf{k})
+
\lambda
\mathcal{L}_{\mathrm{Reg}}(\mathbf{k}),
\label{eq:overall_objective}
\end{equation}
where $\mathcal{L}_{\mathrm{Recon}}$ enforces reconstruction consistency and $\mathcal{L}_{\mathrm{Reg}}$ penalizes redundant representation capacity.

\subsection{Rigid--Soft--Fluid Decomposition}
\label{RSF}

Let $\mathbf{p}=(u,v)^{\top}$ denote a spatial coordinate and $\widetilde{\mathbf{p}}=(u,v,1)^{\top}$ its homogeneous representation. RSF parameterizes the three latent factors as
\begin{equation}
\left\{
\begin{aligned}
R(\mathbf{p},t)
&=
f_R\!\left(
\mathcal{W}
\bigl(\mathbf{p};g_R(t)\bigr)
\right),\\
S(\mathbf{p},t)
&=
f_S(\mathbf{p},t),\\
F(\mathbf{p},t)
&=
f_F(\mathbf{p},t),
\end{aligned}
\right.
\label{eq:rsf_parameterization}
\end{equation}
where $\mathcal{W}\bigl(\mathbf{p};g_R(t)\bigr) = \pi\!\left(g_R(t) \widetilde{\mathbf{p}} \right)$ denotes the time-dependent rigid warp and 
affine transform $\pi$ (\cite{Geocalib,liu2022lightweight})
converts homogeneous coordinates back to the image plane. Thus, $f_R$ represents a canonical anatomical field, while $g_R(t)$ accounts for globally coherent displacement. The functions $f_S$ and $f_F$ directly model non-rigid tissue dynamics and contrast-agent propagation in space and time.

\subsection{Spatial Prior Internalization}
\label{SPI}

A direct optimization of Eq.~\ref{eq:formation_model} allows multiple factors to explain the same variation. To separate their optimization paths, PIAD constructs three branch-specific reconstructions:
\begin{equation}
\left\{
\begin{aligned}
\widehat{Y}_{R}
&=
R\odot
\operatorname{sg}(S\odot F),\\
\widehat{Y}_{S}
&=
S\odot
\operatorname{sg}(R\odot F),\\
\widehat{Y}_{F}
&=
F\odot
\operatorname{sg}(R\odot S),
\end{aligned}
\right.
\label{eq:gradient_isolation}
\end{equation}
where $\operatorname{sg}(\cdot)$ is the stop-gradient operator. The three expressions are identical in the forward pass, $\widehat{Y}_{R} = \widehat{Y}_{S} = \widehat{Y}_{F} = \widehat{Y},$ but differ in their backward paths.

SPI incorporates vascular spatial information into the optimization objective rather than treating the mask as a mandatory inference input. 
Define
$\operatorname{MSE}(A,B;W)=\frac{\sum_{\mathbf{p},t}
W(\mathbf{p},t)
\left[A(\mathbf{p},t)-B(\mathbf{p},t)\right]^2
}{
\sum_{\mathbf{p},t}W(\mathbf{p},t)+\epsilon
},$ where $\epsilon>0$ prevents numerical instability
; setting $W\equiv1$ recovers the unweighted MSE.

Given a vascular prior $ M\in[0,1]^{H\times W\times T}, $ the reconstruction objective is
\begin{equation}
\mathcal{L}_{\mathrm{Recon}}
=
\mathcal{L}_{R}
+
\mathcal{L}_{S}
+
\mathcal{L}_{F},
\label{eq:recon_total}
\end{equation}
with
\begin{equation}
\left\{
\begin{aligned}
\mathcal{L}_{R}
&=
\operatorname{MSE}
(\widehat{Y}_{R},Y;1),\\
\mathcal{L}_{S}
&=
\operatorname{MSE}
(\widehat{Y}_{S},Y;1-M),\\
\mathcal{L}_{F}
&=
\operatorname{MSE}
\left(
\log(\widehat{Y}_{F}+\epsilon),
\log(Y+\epsilon);
M
\right).
\end{aligned}
\right.
\label{eq:spi_objectives}
\end{equation}

The rigid factor is constrained over the full sequence, whereas the soft and fluid factors are emphasized outside and inside the vascular region, respectively. The logarithmic fluid objective increases the relative contribution of weak contrast-agent responses while remaining numerically stable.

\begin{figure}[!ht]
  \centering
  \includegraphics[width=0.46\textwidth]{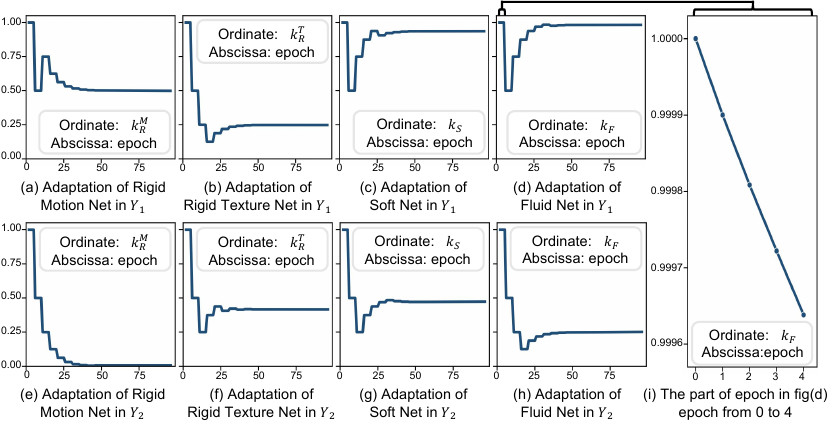}
  \caption{Adaptive capacity evolution during early-stage optimization. The four columns correspond to $g_R$, $f_R$, $f_S$, and $f_F$, respectively, and the two rows show different XCA sequences. The trajectories reflect branch- and sequence-dependent allocation of representation capacity.}
  \label{fig:k_epoch}
  \vspace{-10pt}
\end{figure}

We extract the pseudo Digital Subtraction Angiography ($\widetilde{Y}$) by dividing the original XCA video($Y$) by the predicted rigid layer representation to eliminate static background interference:$\widetilde{Y}^{(\tau)} = Y\div ( R^{(\tau)} +\varepsilon)$,
where $\div$ represents element-wise division.
The vascular prior is refined jointly with decomposition. Starting from $M^{(0)}=\mathcal{S}_{\phi}(\widehat{Y}),$
the prior at optimization iteration $\tau$ is updated as $M^{(\tau+1)} = \mathcal{S}_{\phi} \left( \widetilde{Y}^{(\tau)} \right),$ where $\mathcal{S}_{\phi}$ denotes the segmentation model. 
This defines a synergistic closed loop: cleaner background-suppressed frames from 
the decomposition improve the segmentation, while the refined mask in turn provides 
better spatial guidance for the next optimization step. Since $M$ serves only as an 
internal training signal within this loop, inference requires no external mask.

\begin{algorithm}[tb]
\caption{Fast Update Mechanism for network width $k$.}
\label{alg:fast_update}
\small
\setlength{\baselineskip}{8pt}
\begin{algorithmic}[0]
\State \textbf{Initialize:} $t=0$, $T=5$, $k_{\text{now}}=1$, $[S_{\min}, S_{\max}]=[0, 1]$
\For{each training iteration $t$}
    \State Perform forward/backward, update $k_{\text{now}}$ \Comment{Regular updates}
    \If{$t \pmod{T} == 0$}
        \If{$k_{\text{now}} > k_{\text{pre}}$} \Comment{Increasing trend}
            \State $S_{\min} \gets k_{\text{pre}}$ \Comment{Shrink search interval}
            \If{$k_{\text{now}} > S_{\max}$} 
                \State $S_{\max} \gets (k_{\text{pre}} + 1) / 2$ \Comment{Expand search interval}
            \EndIf
        \Else{} \Comment{Decreasing trend}
            \State $S_{\max} \gets k_{\text{pre}}$ \Comment{Shrink search interval}
            \If{$k_{\text{now}} < S_{\min}$}
                \State $S_{\min} \gets k_{\text{pre}} / 2$ \Comment{Expand search interval}
            \EndIf
        \EndIf
        \State $k_{\text{now}} \gets \frac{S_{\min} + S_{\max}}{2}$ \Comment{Jump update}
        \State $k_{\text{pre}} \gets k_{\text{now}}$ \Comment{Save network width $k$}
    \EndIf
\EndFor
\State \textbf{Return} $k_{now}$
\end{algorithmic}
\end{algorithm}

\subsection{Differentiable Capacity Adaptation}
\label{DCA}

DCA assigns each sub-network $i \in \{ g_R, f_R, f_S, f_F \}$ a continuous capacity variable $k_i\in[0,1]$, where $i$ represents the number of the sub network.
For a sub-network of width $N_i$, the mask vector $\mathbf{a}_i(k_i)=[a_{i,0},\dots,a_{i,N_i-1}]^\top$ has components
$a_{i,n}(k_i)=\sigma\bigl(2(N_i k_i-n)-1\bigr),\quad n=0,\dots,N_i-1$,
where $\sigma$ is the sigmoid function. 

For the $\ell$-th hidden layer of sub-network $i$, 
the forward propagation output after masking is
$ \mathbf{x}_{i,\ell}
= \mathbf{a}_{i}(k_i) \odot
\sin \left[ A_{i,\ell} \left( \mathbf{a}_{i}(k_i) \odot \mathbf{x}_{i,\ell-1} \right) + \mathbf{b}_{i,\ell} \right].$ 
$\frac{\partial\mathcal{L}_{\mathrm{Recon}}}{\partial k_i}
=
\sum_{\ell}\sum_{n}
\frac{\partial\mathcal{L}_{\mathrm{Recon}}}
     {\partial\mathbf{x}_{i,\ell}}
\frac{\partial\mathbf{x}_{i,\ell}}
     {\partial\mathbf{a}_{i}}
\frac{\partial\mathbf{a}_{i}}
     {\partial a_{i,n}}
\frac{\partial a_{i,n}}
     {\partial k_i}$,
     which explicitly connects reconstruction quality to the enabled width of net.

A sub-network of width $N_i$ has $\mathcal{O}(N_i^2)$ parameters.
With masking, the enabled width becomes $N_i k_i$, yielding $\mathcal{O}((N_i k_i)^2)$ parameters.
The regularization loss is therefore:
\begin{equation}
\mathcal{L}_{\mathrm{Reg}}
=
\frac{
\sum_i(N_i k_i)^2
}{
\sum_iN_i^2
}.
\label{eq:loss_reg}
\end{equation}
where $N_i$ is the non-learnable maximum width of net $i$ and $k_i$ is a learnable parameter controlling the enable width.

Different latent factors converge to different $k_i$, allowing the available representation resources to follow their distinct spatial and temporal complexity.
The trajectories of $k_i$ frequently exhibit a U-shaped pattern during the early training phase (Fig.\ref{fig:k_epoch}(b--d)(f--h)). 
This phenomenon arises from the confrontation between $\mathcal{L}_{\text{Recon}}$ and $\mathcal{L}_{\text{Reg}}$. 
At the onset of training, since the networks have not yet learned meaningful data representations, the state of any sub-network yields a negligible variance in reconstruction quality. 
Consequently, during the initialization phase, all sub-networks are penalized as structural redundancies due to the absence of informed knowledge, driving all $k_i$ values to drop sharply. 
As net $i$ progressively learns useful representations during training, it becomes capable of improving reconstruction quality, and consequently $\mathcal{L}_{\text{recon}}$ drives $k_i$ back up.

To address the slow convergence of the masking parameter (occlusion degree, $k$) during the initial training phase, we propose a fast update mechanism inspired by the interval bisection method. The core idea is to enforce periodic numerical jumps early in training, thereby rapidly steering the parameter toward an optimal subspace of its target distribution. As described in Algorithm~\ref{alg:fast_update}, this mechanism maintains a dynamic search interval $[S_{\min}, S_{\max}]$ (initialized to $[0,1]$) to track the best parameter range.
With this algorithm, multiple regular updates will be followed by a single jump update. As shown in Fig.\ref{fig:k_epoch}(i), the regular update amplitude between two adjacent jumps is very small.

\begin{figure*}[!ht]
  \centering
  \includegraphics[width=0.99\textwidth]{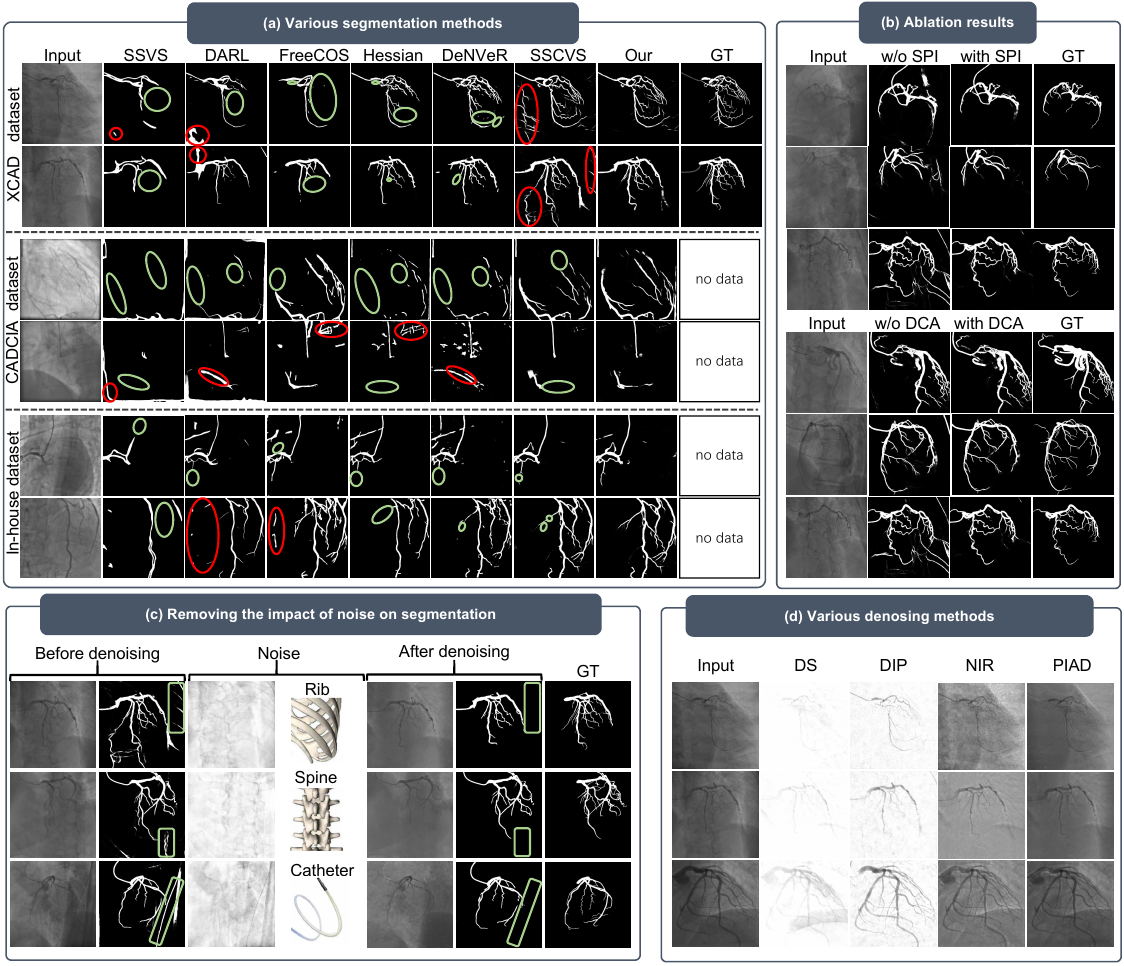}
  \caption{\textbf{Qualitative evaluation of vascular segmentation and XCA decomposition.} (a) Visual comparison of representative vessel segmentation methods on the XACV, CADICA, and in-house datasets. Red circles highlight false-positive responses or residual background structures, whereas green circles indicate missed, fragmented, or incomplete vessels. The selected cases cover clearly visible vessels, weak contrast-agent filling, and incomplete coronary appearance caused by unfavorable acquisition angles. Ground-truth annotations are unavailable for CADICA and in-house dataset. (b) Visualization of ablation effects of SPI and DCA. (c) Effect of decomposition-based denoising on downstream segmentation. PIAD separates interference caused by ribs, the spine, and catheters while preserving vascular structures, leading to cleaner segmentation results. (d) Visual comparison of different decomposition methods, including DS, DIP, NIR, and PIAD. PIAD more effectively suppresses background interference while retaining vascular continuity and fine vessel details.}
  \label{fig:visualization}
  \vspace{-10pt}
\end{figure*}

\begin{table*}[!ht]
\centering
\caption{
Quantitative comparison of vascular segmentation methods on XACV. Results are reported as $\mathrm{mean}\pm\mathrm{std}$ (\%). The best result for each metric is shown in \textbf{bold}. }
\label{tab:results}
\scriptsize
\setlength{\tabcolsep}{1.2pt}
\renewcommand{\arraystretch}{0.72}
\begin{tabular}{@{}l c c c c c c c c c@{}}
\toprule
\textbf{Method}
& \textbf{clDice} $\uparrow$
& \textbf{NSD} $\uparrow$
& \textbf{IoU} $\uparrow$
& \textbf{Dice} $\uparrow$
& \textbf{Acc.} $\uparrow$
& \textbf{Sn.} $\uparrow$
& \textbf{Sp.} $\uparrow$
& \textbf{AUROC} $\uparrow$
& \textbf{AUPRC} $\uparrow$ \\
\midrule

SSVS~\cite{SSVS}
& 28.87$_{\pm 8.16}$
& 58.05$_{\pm 9.38}$
& 25.63$_{\pm 7.74}$
& 40.18$_{\pm 10.14}$
& 92.36$_{\pm 2.30}$
& 29.98$_{\pm 7.95}$
& 98.46$_{\pm 0.82}$
& 64.47$_{\pm 4.05}$
& 26.83$_{\pm 8.70}$ \\

DARL~\cite{DARL}
& 54.85$_{\pm 10.96}$
& 73.15$_{\pm 9.49}$
& 42.09$_{\pm 9.90}$
& 58.48$_{\pm 11.08}$
& 94.16$_{\pm 1.64}$
& 48.70$_{\pm 7.07}$
& 98.59$_{\pm 1.51}$
& 80.85$_{\pm 3.97}$
& 53.47$_{\pm 15.30}$ \\

FreeCOS~\cite{FreeCOS}
& 50.69$_{\pm 16.47}$
& 71.66$_{\pm 11.29}$
& 43.96$_{\pm 15.24}$
& 59.34$_{\pm 16.45}$
& 94.83$_{\pm 1.53}$
& 48.83$_{\pm 17.69}$
& 98.94$_{\pm 0.79}$
& 77.53$_{\pm 8.71}$
& 52.92$_{\pm 15.85}$ \\

Hessian~\cite{Hessian2}
& 61.24$_{\pm 11.84}$
& 77.35$_{\pm 9.53}$
& 46.25$_{\pm 11.04}$
& 62.39$_{\pm 11.37}$
& 94.76$_{\pm 1.91}$
& 52.37$_{\pm 13.85}$
& \textbf{99.10$_{\pm 0.89}$}
& 78.08$_{\pm 5.74}$
& 51.55$_{\pm 10.04}$ \\

DeNVeR~\cite{DeNVeR}
& 61.37$_{\pm 12.18}$
& 78.08$_{\pm 9.89}$
& 49.97$_{\pm 11.88}$
& 65.72$_{\pm 11.72}$
& 95.16$_{\pm 1.72}$
& 56.52$_{\pm 13.23}$
& 99.03$_{\pm 0.79}$
& 83.42$_{\pm 6.17}$
& 62.12$_{\pm 12.71}$ \\

SSCVS~\cite{SSCVS}
& 74.15$_{\pm 11.27}$
& 86.69$_{\pm 9.01}$
& 64.56$_{\pm 11.17}$
& 77.78$_{\pm 10.13}$
& 96.21$_{\pm 1.45}$
& 81.03$_{\pm 11.16}$
& 97.63$_{\pm 1.13}$
& 96.23$_{\pm 3.47}$
& 80.77$_{\pm 10.48}$ \\

\textbf{SSCVS+PIAD}
& \textbf{76.86$_{\pm 10.05}$}
& \textbf{88.98$_{\pm 7.99}$}
& \textbf{66.75$_{\pm 9.74}$}
& \textbf{79.54$_{\pm 8.97}$}
& \textbf{96.43$_{\pm 1.49}$}
& \textbf{82.87$_{\pm 10.59}$}
& 97.67$_{\pm 1.11}$
& \textbf{96.74$_{\pm 3.30}$}
& \textbf{82.72$_{\pm 8.71}$} \\

\bottomrule
\end{tabular}
\end{table*}

\begin{table*}[!ht]
\vspace{-8pt}
\centering
\caption{Effects of different decomposition methods—DS, DIP, NIR, Our PIAD—on downstream segmentation. Values in parentheses denote absolute changes relative to the corresponding segmentation baseline. Red and blue indicate statistically significant increases and decreases, respectively; black indicates a nonsignificant change. Bold $p$-values denote $p\geq0.05$. }
\label{tab:robustness}
\tiny
\setlength{\tabcolsep}{1pt}
\renewcommand{\arraystretch}{0.65}
\begin{tabular}{@{}l *{14}{c}@{}}
\toprule
&
\multicolumn{2}{c}{\textbf{clDice}}
& \multicolumn{2}{c}{\textbf{NSD}}
& \multicolumn{2}{c}{\textbf{IoU}}
& \multicolumn{2}{c}{\textbf{Dice}}
& \multicolumn{2}{c}{\textbf{Acc.}}
& \multicolumn{2}{c}{\textbf{Sn.}}
& \multicolumn{2}{c}{\textbf{Sp.}} \\
\cmidrule(lr){2-3}
\cmidrule(lr){4-5}
\cmidrule(lr){6-7}
\cmidrule(lr){8-9}
\cmidrule(lr){10-11}
\cmidrule(lr){12-13}
\cmidrule(lr){14-15}
\textbf{Method}
& Mean & $p$-value
& Mean & $p$-value
& Mean & $p$-value
& Mean & $p$-value
& Mean & $p$-value
& Mean & $p$-value
& Mean & $p$-value \\
\midrule

SSVS+DS &
28.39 \textcolor{black}{(-0.48)} & $\mathbf{5{\scriptstyle\times}10^{-1}}$ &
57.92 \textcolor{black}{(-0.13)} & $\mathbf{9{\scriptstyle\times}10^{-1}}$ &
23.98 \textcolor{blue}{(-1.65)} & $1{\scriptstyle\times}10^{-2}$ &
38.15 \textcolor{blue}{(-2.03)} & $2{\scriptstyle\times}10^{-2}$ &
92.67 \textcolor{red}{(+0.31)} & $5{\scriptstyle\times}10^{-4}$ &
26.14 \textcolor{blue}{(-3.84)} & $2{\scriptstyle\times}10^{-8}$ &
99.24 \textcolor{red}{(+0.78)} & $4{\scriptstyle\times}10^{-34}$ \\

SSVS+DIP &
\textbf{34.64 \textcolor{red}{(+5.77)}} & $2{\scriptstyle\times}10^{-23}$ &
\textbf{61.49 \textcolor{red}{(+3.44)}} & $3{\scriptstyle\times}10^{-10}$ &
\textbf{32.51 \textcolor{red}{(+6.88)}} & $4{\scriptstyle\times}10^{-35}$ &
\textbf{48.64 \textcolor{red}{(+8.46)}} & $1{\scriptstyle\times}10^{-33}$ &
\textbf{93.57 \textcolor{red}{(+1.21)}} & $1{\scriptstyle\times}10^{-47}$ &
\textbf{35.27 \textcolor{red}{(+5.29)}} & $2{\scriptstyle\times}10^{-23}$ &
\textbf{99.26 \textcolor{red}{(+0.80)}} & $8{\scriptstyle\times}10^{-37}$ \\

SSVS+NIR &
31.37 \textcolor{red}{(+2.50)} & $5{\scriptstyle\times}10^{-6}$ &
59.44 \textcolor{red}{(+1.39)} & $3{\scriptstyle\times}10^{-2}$ &
28.05 \textcolor{red}{(+2.42)} & $2{\scriptstyle\times}10^{-6}$ &
43.43 \textcolor{red}{(+3.25)} & $6{\scriptstyle\times}10^{-7}$ &
93.07 \textcolor{red}{(+0.71)} & $6{\scriptstyle\times}10^{-21}$ &
30.70 \textcolor{black}{(+0.72)} & $\mathbf{1{\scriptstyle\times}10^{-1}}$ &
99.19 \textcolor{red}{(+0.73)} & $5{\scriptstyle\times}10^{-36}$ \\

SSVS+PIAD &
30.81 \textcolor{red}{(+1.94)} & $2{\scriptstyle\times}10^{-5}$ &
59.57 \textcolor{red}{(+1.52)} & $1{\scriptstyle\times}10^{-3}$ &
27.19 \textcolor{red}{(+1.56)} & $3{\scriptstyle\times}10^{-4}$ &
42.26 \textcolor{red}{(+2.08)} & $1{\scriptstyle\times}10^{-4}$ &
92.81 \textcolor{red}{(+0.45)} & $2{\scriptstyle\times}10^{-11}$ &
30.50 \textcolor{black}{(+0.52)} & $\mathbf{2{\scriptstyle\times}10^{-1}}$ &
98.89 \textcolor{red}{(+0.43)} & $1{\scriptstyle\times}10^{-18}$ \\

\midrule

DARL+DS &
41.13 \textcolor{blue}{(-13.72)} & $5{\scriptstyle\times}10^{-59}$ &
61.68 \textcolor{blue}{(-11.47)} & $6{\scriptstyle\times}10^{-42}$ &
29.88 \textcolor{blue}{(-12.21)} & $8{\scriptstyle\times}10^{-47}$ &
45.42 \textcolor{blue}{(-13.06)} & $1{\scriptstyle\times}10^{-43}$ &
92.28 \textcolor{blue}{(-1.88)} & $4{\scriptstyle\times}10^{-31}$ &
37.47 \textcolor{blue}{(-11.23)} & $5{\scriptstyle\times}10^{-57}$ &
97.68 \textcolor{blue}{(-0.91)} & $2{\scriptstyle\times}10^{-13}$ \\

DARL+DIP &
51.28 \textcolor{blue}{(-3.57)} & $8{\scriptstyle\times}10^{-11}$ &
72.43 \textcolor{black}{(-0.72)} & $\mathbf{1{\scriptstyle\times}10^{-1}}$ &
42.38 \textcolor{black}{(+0.29)} & $\mathbf{6{\scriptstyle\times}10^{-1}}$ &
59.09 \textcolor{black}{(+0.61)} & $\mathbf{3{\scriptstyle\times}10^{-1}}$ &
94.42 \textcolor{red}{(+0.26)} & $1{\scriptstyle\times}10^{-2}$ &
47.01 \textcolor{blue}{(-1.69)} & $2{\scriptstyle\times}10^{-5}$ &
\textbf{99.10 \textcolor{red}{(+0.51)}} & $2{\scriptstyle\times}10^{-7}$ \\

DARL+NIR &
49.50 \textcolor{blue}{(-5.35)} & $1{\scriptstyle\times}10^{-21}$ &
71.02 \textcolor{blue}{(-2.13)} & $2{\scriptstyle\times}10^{-5}$ &
38.30 \textcolor{blue}{(-3.79)} & $1{\scriptstyle\times}10^{-11}$ &
54.79 \textcolor{blue}{(-3.69)} & $2{\scriptstyle\times}10^{-9}$ &
93.70 \textcolor{blue}{(-0.46)} & $1{\scriptstyle\times}10^{-5}$ &
45.04 \textcolor{blue}{(-3.66)} & $2{\scriptstyle\times}10^{-15}$ &
98.49 \textcolor{black}{(-0.10)} & $\mathbf{2{\scriptstyle\times}10^{-1}}$ \\

DARL+PIAD &
\textbf{58.71 \textcolor{red}{(+3.86)}} & $4{\scriptstyle\times}10^{-13}$ &
\textbf{77.78 \textcolor{red}{(+4.63)}} & $5{\scriptstyle\times}10^{-17}$ &
\textbf{45.74 \textcolor{red}{(+3.65)}} & $3{\scriptstyle\times}10^{-11}$ &
\textbf{62.31 \textcolor{red}{(+3.83)}} & $1{\scriptstyle\times}10^{-10}$ &
\textbf{94.71 \textcolor{red}{(+0.55)}} & $1{\scriptstyle\times}10^{-8}$ &
\textbf{51.23 \textcolor{red}{(+2.53)}} & $2{\scriptstyle\times}10^{-10}$ &
99.00 \textcolor{red}{(+0.41)} & $2{\scriptstyle\times}10^{-6}$ \\

\midrule

SSCVS+DS &
64.62 \textcolor{blue}{(-9.53)} & $4{\scriptstyle\times}10^{-32}$ &
80.80 \textcolor{blue}{(-5.89)} & $3{\scriptstyle\times}10^{-22}$ &
53.92 \textcolor{blue}{(-10.64)} & $5{\scriptstyle\times}10^{-32}$ &
68.78 \textcolor{blue}{(-9.00)} & $2{\scriptstyle\times}10^{-27}$ &
95.30 \textcolor{blue}{(-0.91)} & $2{\scriptstyle\times}10^{-18}$ &
63.01 \textcolor{blue}{(-18.02)} & $7{\scriptstyle\times}10^{-60}$ &
\textbf{98.35 \textcolor{red}{(+0.72)}} & $3{\scriptstyle\times}10^{-17}$ \\

SSCVS+DIP &
73.67 \textcolor{blue}{(-0.48)} & $3{\scriptstyle\times}10^{-2}$ &
85.90 \textcolor{blue}{(-0.79)} & $2{\scriptstyle\times}10^{-4}$ &
63.44 \textcolor{blue}{(-1.12)} & $2{\scriptstyle\times}10^{-6}$ &
76.95 \textcolor{blue}{(-0.83)} & $1{\scriptstyle\times}10^{-5}$ &
96.09 \textcolor{blue}{(-0.12)} & $5{\scriptstyle\times}10^{-5}$ &
79.42 \textcolor{blue}{(-1.61)} & $1{\scriptstyle\times}10^{-7}$ &
97.58 \textcolor{black}{(-0.05)} & $\mathbf{2{\scriptstyle\times}10^{-1}}$ \\

SSCVS+NIR &
75.68 \textcolor{red}{(+1.53)} & $1{\scriptstyle\times}10^{-6}$ &
88.04 \textcolor{red}{(+1.35)} & $1{\scriptstyle\times}10^{-6}$ &
64.59 \textcolor{black}{(+0.03)} & $\mathbf{9{\scriptstyle\times}10^{-1}}$ &
77.98 \textcolor{black}{(+0.20)} & $\mathbf{5{\scriptstyle\times}10^{-1}}$ &
96.02 \textcolor{blue}{(-0.19)} & $3{\scriptstyle\times}10^{-4}$ &
\textbf{83.94 \textcolor{red}{(+2.91)}} & $1{\scriptstyle\times}10^{-29}$ &
97.12 \textcolor{blue}{(-0.51)} & $2{\scriptstyle\times}10^{-16}$ \\

SSCVS+PIAD &
\textbf{76.86 \textcolor{red}{(+2.71)}} & $6{\scriptstyle\times}10^{-17}$ &
\textbf{88.98 \textcolor{red}{(+2.29)}} & $4{\scriptstyle\times}10^{-15}$ &
\textbf{66.75 \textcolor{red}{(+2.19)}} & $6{\scriptstyle\times}10^{-11}$ &
\textbf{79.54 \textcolor{red}{(+1.76)}} & $1{\scriptstyle\times}10^{-10}$ &
\textbf{96.43 \textcolor{red}{(+0.22)}} & $2{\scriptstyle\times}10^{-6}$ &
82.87 \textcolor{red}{(+1.84)} & $1{\scriptstyle\times}10^{-17}$ &
97.67 \textcolor{black}{(+0.04)} & $\mathbf{3{\scriptstyle\times}10^{-1}}$ \\

\bottomrule
\end{tabular}
\vspace{-10pt}
\end{table*}

\begin{table}[t]
\centering
\caption{Comparison of Two Types of Net-width adaptation Strategies: Multi-level Joint Training and Our DCA. ``Time'' indicates the average training time per video (in minutes).
}
\label{tab:results_DCA}
\setlength{\tabcolsep}{4pt}
\renewcommand{\arraystretch}{0.65}

\scriptsize
\begin{tabular}{@{}l c c c c c c@{}}
\toprule
Method & Time $\downarrow$ & $level$ & clDice $\uparrow$ & NSD $\uparrow$ & IoU $\uparrow$ & Dice $\uparrow$ \\
\midrule

\multirow{3}{*}{SN\cite{SN}} & \multirow{3}{*}{21.64} & 100\% & 74.57 & 87.09 & 64.99 & 78.14 \\
\cmidrule(lr){3-7}
& & 50\% & 76.00 & 88.41 & 66.27 & 79.16 \\
\cmidrule(lr){3-7}
& & 25\% & 76.12 & 88.25 & 65.67 & 78.75 \\

\midrule

DSN\cite{DSN} & 9.26 &  & 76.63 & 88.95 & 66.52 & 79.33 \\

\midrule

Ours & \textbf{7.73} &  & \textbf{76.86} & \textbf{88.98} & \textbf{66.75} & \textbf{79.54} \\
\bottomrule
\end{tabular}
\vspace{-8pt}
\end{table}

\newcommand{\abcell}[4]{\makecell[c]{#1\,\textcolor{#4}{(#2)}\\[-1.5pt]
        {\fontsize{5.3}{5.5}\selectfont $p=#3$}}}

\section{Experiments}
\subsection{Experimental settings}

\textbf{Datasets.} Experiments were conducted on the public XACV~\cite{DeNVeR} and CADICA~\cite{CADICA} datasets, together with the in-house dataset. These datasets cover complementary imaging conditions: XACV primarily contains clearly delineated coronary vessels, CADICA includes sequences with insufficient contrast-agent filling, and in-house dataset contains challenging cases acquired from suboptimal imaging angles. 
Due to CADICA and in-house dataset not providing manual pixel-level annotations, only XACV was quantitatively evaluated.
Since PIAD requires no manual annotations during optimization, all ground-truth masks of XACV are used for evaluation and not for training.
The three datasets are: XACV (59 patients, 111 videos, 9,626 frames, 221 with pixel-level vessel masks), CADICA (42 patients, 537 videos, 25,437 frames), and an in-house dataset (4 patients, 43 videos, 3,167 frames).
Our method performs per-video test-time training, hence no training/test split is required.

\textbf{Implementation details.}
All four decomposition sub-networks adopt SIREN~\cite{SIREN}, and the segmentation network $\mathcal{S}_{\phi}$ is an SSCVS~\cite{SSCVS} pretrained without any XACV data.
In Eq.~\ref{eq:overall_objective}, we set $\lambda=5$.

\textbf{Evaluation Metrics.} 
We assess the layer decomposition method indirectly through downstream vessel segmentation for two primary reasons. First, coronary angiograms lack ground-truth layer annotations, as both the foreground and background are in continuous motion, preventing the isolation of any single layer for annotation. Second, the fundamental goal in coronary angiography is vessel localization, making segmentation a more direct measure of task performance.
Segmentation performance was assessed from three complementary perspectives: vascular topology, contour accuracy, and region coverage. Specifically, clDice evaluates the topological connectivity of the vascular skeleton, while normalized surface distance (NSD) measures contour agreement. Region-level performance was quantified using intersection over union (IoU), Dice coefficient, accuracy (Acc.), sensitivity (Sn.), and specificity (Sp.). 
AUROC and AUPRC measure pixel-level discrimination under class imbalance.

\subsection{Comparison with Other Methods}

\textbf{Vessel Segmentation.}
Table~\ref{tab:results} presents the quantitative comparison on XACV. SSCVS+PIAD achieves the best performance in eight of the nine reported metrics, including topology-aware, boundary-aware, overlap-based, and class-imbalance-sensitive measures. 
These results indicate that PIAD improves the structural quality of the representation supplied to the downstream segmenter rather than merely altering its decision threshold.
The qualitative comparisons in Fig.~\ref{fig:visualization}(a) are consistent with the quantitative results. Competing methods frequently confuse background structures with vessels or omit weak distal branches. PIAD suppresses non-vascular interference while retaining more continuous vascular topology. The examples from CADICA and in-house dataset additionally illustrate robustness to insufficient contrast-agent filling and unfavorable imaging angles.

\textbf{Decomposition and denoising.}
Fig.~\ref{fig:visualization}(c) further shows that background suppression improves downstream segmentation, whereas Fig.~\ref{fig:visualization}(d) demonstrates the corresponding advantage over alternative decomposition methods.

\textbf{Plug and Play.}
Table~\ref{tab:robustness} further evaluates the compatibility of different decomposition methods with SSVS, DARL, and SSCVS. DS frequently reduces topology and overlap accuracy, while DIP and NIR exhibit backbone-dependent behavior. In contrast, PIAD consistently improves clDice, NSD, IoU, and Dice across all three segmentation backbones. The gains are statistically significant for nearly all topology- and region-level metrics, indicating that the benefit is not restricted to a particular segmentation architecture.
As shown in Fig.~\ref{fig:visualization}(d), PIAD's denoising mainly suppresses subtle background noise that causes ambiguity while preserving coarse shadow contours that are less confusing.
Since SSVS has very limited segmentation capability and is severely disturbed even by coarse shadow contours, PIAD achieves the best improvement on the stronger SSCVS and the moderate DARL but is not optimal on the weakest SSVS.

\textbf{Adaptation training.}
Table~\ref{tab:results_DCA} compares the three-level (multi-level) joint training strategy with our strategy. 
The SN method fixes the width for all networks during testing, and its total loss is the sum of the losses from the three levels, thus requiring three forward passes, which results in longer training time. 
The D-SN method can automatically switch among the three levels, but it still cannot perform continuous adaptive width adjustment.
Our strategy not only achieves the best quality but also requires the shortest training time.

\begin{table}[t]
    \centering
    \tiny
    \setlength{\tabcolsep}{1.0pt}
    \renewcommand{\arraystretch}{0.85}
    \caption{
    Ablation analysis of PIAD and its internal components.
    Each cell reports the score, the absolute change relative to the complete
    framework in parentheses, and the corresponding $p$-value.
    }
    \label{tab:ablation_all}
    \begin{tabular}{@{}l *{8}{c}@{}}
        \toprule
        \textbf{}
        & \multicolumn{2}{c}{\textbf{clDice}}
        & \multicolumn{2}{c}{\textbf{NSD}}
        & \multicolumn{2}{c}{\textbf{IoU}}
        & \multicolumn{2}{c}{\textbf{Dice}} \\
        \cmidrule(lr){2-3}
        \cmidrule(lr){4-5}
        \cmidrule(lr){6-7}
        \cmidrule(lr){8-9}
        & Mean & $p$-value
        & Mean & $p$-value
        & Mean & $p$-value
        & Mean & $p$-value \\
        \midrule

        \multicolumn{9}{@{}l}{\textbf{Ablation experiments at the module-level}} \\[1pt]

        w/o RSF
        & 74.2 \textcolor{blue}{(-2.7)} & $10^{-17}$
        & 86.7 \textcolor{blue}{(-2.3)} & $10^{-15}$
        & 64.6 \textcolor{blue}{(-2.2)} & $10^{-11}$
        & 77.8 \textcolor{blue}{(-1.8)} & $10^{-10}$ \\

        w/o SPI
        & 75.6 \textcolor{blue}{(-1.2)} & $10^{-8}$
        & 87.7 \textcolor{blue}{(-1.2)} & $10^{-9}$
        & 65.1 \textcolor{blue}{(-1.7)} & $10^{-11}$
        & 78.3 \textcolor{blue}{(-1.2)} & $10^{-10}$ \\

        w/o DCA
        & 75.4 \textcolor{blue}{(-1.5)} & $10^{-12}$
        & 87.9 \textcolor{blue}{(-1.1)} & $10^{-8}$
        & 65.8 \textcolor{blue}{(-1.0)} & $10^{-6}$
        & 78.8 \textcolor{blue}{(-0.8)} & $10^{-6}$ \\

        \addlinespace[2pt]
        \midrule
        \multicolumn{9}{@{}l}{\textbf{Ablation experiments at the component-level within the RSF module}} \\[1pt]

        w/o Fluid
        & 76.7 \textcolor{black}{(-0.2)} & $\boldsymbol{10^{-1}}$
        & 88.8 \textcolor{black}{(-0.2)} & $\boldsymbol{10^{-1}}$
        & 65.8 \textcolor{blue}{(-1.0)} & $10^{-6}$
        & 78.9 \textcolor{blue}{(-0.6)} & $10^{-5}$ \\

        w/o Soft
        & 76.7 \textcolor{black}{(-0.3)} & $\boldsymbol{10^{-1}}$
        & 88.7 \textcolor{black}{(-0.3)} & $\boldsymbol{10^{-1}}$
        & 65.9 \textcolor{blue}{(-0.9)} & $10^{-6}$
        & 78.9 \textcolor{blue}{(-0.6)} & $10^{-4}$ \\

        \addlinespace[2pt]
        \midrule
        \multicolumn{9}{@{}l}{\textbf{Ablation experiments at the component-level within the SPI module}} \\[1pt]

        w/o DynPrior
        & 76.5 \textcolor{blue}{(-0.4)} & $10^{-2}$
        & 88.9 \textcolor{black}{(-0.1)} & $\boldsymbol{10^{-1}}$
        & 66.4 \textcolor{blue}{(-0.4)} & $10^{-2}$
        & 79.2 \textcolor{blue}{(-0.3)} & $10^{-2}$ \\

        w/o LogMSE
        & 75.8 \textcolor{blue}{(-1.1)} & $10^{-6}$
        & 87.8 \textcolor{blue}{(-1.2)} & $10^{-9}$
        & 65.2 \textcolor{blue}{(-1.6)} & $10^{-10}$
        & 78.4 \textcolor{blue}{(-1.2)} & $10^{-9}$ \\

        \addlinespace[2pt]
        \midrule
        \multicolumn{9}{@{}l}{\textbf{Ablation experiments at the component-level within the DCA module}} \\[1pt]

        w/o FastUpdate
        & 75.7 \textcolor{blue}{(-1.2)} & $10^{-8}$
        & 88.1 \textcolor{blue}{(-0.9)} & $10^{-5}$
        & 66.0 \textcolor{blue}{(-0.8)} & $10^{-4}$
        & 78.9 \textcolor{blue}{(-0.6)} & $10^{-4}$ \\

        w/o Smooth-$\mathbf{a}$
        & 76.7 \textcolor{black}{(-0.1)} & $\boldsymbol{10^{-1}}$
        & 88.9 \textcolor{black}{(-0.1)} & $\boldsymbol{10^{-1}}$
        & 66.6 \textcolor{black}{(-0.1)} & $\boldsymbol{10^{-1}}$
        & 79.4 \textcolor{black}{(-0.1)} & $\boldsymbol{10^{-1}}$ \\

        \bottomrule
    \end{tabular}
\vspace{-8pt}
\end{table}

\subsection{Ablation Study}
Table~\ref{tab:ablation_all} evaluates the major modules of PIAD and their internal design choices. All variants were evaluated under the same settings, and the reported changes were computed relative to the complete framework.

\textbf{PIAD framework (\S\ref{PIAD}).}
Removing any of the three principal modules produces statistically significant degradation across all four metrics.
The largest drop occurs without RSF, with clDice, NSD, IoU, and Dice decreasing by 2.7, 2.3, 2.2, and 1.8 points, respectively.
This is because removing RSF disables the denoising pipeline, reducing segmentation to the SSCVS baseline.
Removing SPI also consistently degrades topology, boundary, and region accuracy; in this variant, the guided reconstruction objective is replaced by $\mathcal{L}_{\mathrm{recon}}^{\mathrm{NonGuid}}=\operatorname{MSE}(\widehat{Y},Y)$, thereby eliminating the spatial constraints supplied by segmentation.
The degradation without DCA further shows that fixed-capacity subnetworks are less effective at balancing the heterogeneous representation requirements of the three latent factors.
Ablation visualizations for SPI and DCA are shown in Fig.~\ref{fig:visualization}(b); RSF ablation results correspond to the SSCVS column in Fig.~\ref{fig:visualization}(a).

\textbf{RSF module (\S\ref{RSF}).}
Removing a sub-network also removes its corresponding term from $\mathcal{L}_{\mathrm{recon}}$. 
Removing the fluid or soft component has a smaller influence on clDice and NSD, but produces statistically significant reductions in IoU and Dice. This pattern indicates that fluid and soft representations mainly improve regional delineation, while the rigid component dominates topology preservation and background suppression. Together, the three components provide complementary representations of anatomical structure, tissue deformation, and contrast-agent dynamics.

\textbf{SPI module (\S\ref{SPI}).}
Disabling \textit{DynPrior} produces smaller but significant decreases in clDice, IoU, and Dice, while the NSD change is not statistically significant. The result supports the role of dynamic prior refinement in progressively coupling background suppression with vascular-mask improvement. Finally, replacing LogMSE with $\mathcal{L}_{\mathrm{F}}^{\mathrm{NonLog}} = \operatorname{MSE}(\widehat{Y}_{F},Y;M)$ causes consistent degradation across all metrics, indicating that logarithmic reconstruction is important for retaining weak, low-intensity vascular responses.

\textbf{DCA module (\S\ref{DCA}).} 
Removing \textit{FastUpdate} also causes significant degradation across all metrics, indicating that periodic interval-based updates improve exploration of the capacity space during early optimization. For \textit{w/o Smooth}-$\mathbf a$, the differentiable masking vector is replaced by the hard-clipping formulation 
$a_{i,n}^{sharp}(k_i) = clamp \left(N_i k_i-n ;\min=0,\max=1 \right)$.
The resulting changes are small and statistically nonsignificant. Thus, the smooth relaxation preserves segmentation accuracy while providing a continuous gradient path between the capacity variables and the reconstruction objective, avoiding the nonsmooth transitions introduced by hard clipping.

\section{Conclusion}

PIAD internalizes vascular priors into reconstruction objectives and adaptively allocates sub-network capacity, thereby suppressing background interference and preserving vessel continuity without paired clean sequences or layer-level annotations. Experimental results show consistent improvements in downstream segmentation across different backbones, indicating that motion-semantic factorization and capacity-adaptive decomposition produce cleaner and more transferable vascular representations.

\section*{Ethical Statement}
This work did not involve human subjects or animals in its research.

\section*{Code Availability}
The source code of this work is publicly available at \url{https://github.com/bigOrange123456789/PIAD}.

\section*{Acknowledgment}
This work was supported in part by the National Key Research and Development Program of China under Grant Nos. 2023YFB4705200 and 2024YFB2605500, the National Natural Science Foundation of China under Grant Nos. 62576252 and 52575034, the Natural Science Foundation of Shanghai under Grant No. 25ZR1401346, the Shanghai Leading Talent Program of Eastern Talent Plan under Grant No. BJKJ2025024, and the Fundamental Research Funds for the Central Universities.

\bibliography{references}

\end{document}